\documentclass[journal=nalefd,manuscript=letter]{achemso}

\usepackage[T1]{fontenc}
\usepackage{siunitx}
\usepackage{hyperref,doi}
\usepackage{float} 
\usepackage{pdfpages}

\hypersetup{colorlinks=true,citecolor=blue,linkcolor=blue,urlcolor=blue}
\setkeys{acs}{doi=true}
	
\newcommand{\Vg}{$V_{\mathrm{G}}$~}
\newcommand{\uJcm}{\si{\micro\joule\per\centi\metre\squared}}
\newcommand{\um}{\si{\micro\metre}~}

\author{Irantzu Landa}
\affiliation[Milano]
{Dipartimento di Fisica, Politecnico di Milano, Piazza Leonardo da Vinci 32, 20133 Milano, Italy}

\author{Charles J. Sayers}
\affiliation[Milano]
{Dipartimento di Fisica, Politecnico di Milano, Piazza Leonardo da Vinci 32, 20133 Milano, Italy}
\email{charles.sayers@polimi.it}

\author{Francesco Gucci}
\affiliation[Milano]
{Dipartimento di Fisica, Politecnico di Milano, Piazza Leonardo da Vinci 32, 20133 Milano, Italy}

\author{Armando Genco}
\affiliation[Milano]
{Dipartimento di Fisica, Politecnico di Milano, Piazza Leonardo da Vinci 32, 20133 Milano, Italy}

\author{Nikil Paithankar}
\affiliation[Como]
{L-NESS, Dipartimento di Fisica, Politecnico di Milano, Via Anzani 42, 22100 Como, Italy}

\author{Luca Anzi}
\affiliation[Como]
{L-NESS, Dipartimento di Fisica, Politecnico di Milano, Via Anzani 42, 22100 Como, Italy}

\author{Roman Sordan}
\affiliation[Como]
{L-NESS, Dipartimento di Fisica, Politecnico di Milano, Via Anzani 42, 22100 Como, Italy}

\author{James A. Kerfoot}
\affiliation[Cambridge]
{Cambridge Graphene Centre, University of Cambridge, 9 JJ Thomson Avenue, Cambridge CB3 0FA, United Kingdom}

\author{Alisson R. Cadore}
\affiliation[Cambridge]
{Cambridge Graphene Centre, University of Cambridge, 9 JJ Thomson Avenue, Cambridge CB3 0FA, United Kingdom}
\altaffiliation{Brazilian Nanotechnology National Laboratory, Brazilian Center for Research in Energy and Materials, Campinas, São Paulo 13083-200, Brazil}

\author{Barbara L. T. Rosa}
\affiliation[Cambridge]
{Cambridge Graphene Centre, University of Cambridge, 9 JJ Thomson Avenue, Cambridge CB3 0FA, United Kingdom}

\author{Evgeny M. Alexeev}
\affiliation[Cambridge]
{Cambridge Graphene Centre, University of Cambridge, 9 JJ Thomson Avenue, Cambridge CB3 0FA, United Kingdom}

\author{K. Watanabe}
\affiliation[NIMS]
{Research Center for Functional Materials, Transport and Energy, National Institute for Materials Science, Tsukuba, 305-0044, Japan}

\author{T. Taniguchi}
\affiliation[NIMS]
{Research Center for Functional Materials, Transport and Energy, National Institute for Materials Science, Tsukuba, 305-0044, Japan}

\author{S. Tongay}
\affiliation[Arizona]
{School for Engineering of Matter, Transport and Energy, Arizona State University, Tempe, 85287, AZ, USA}

\author{Andrea C. Ferrari}
\affiliation[Cambridge]
{Cambridge Graphene Centre, University of Cambridge, 9 JJ Thomson Avenue, Cambridge CB3 0FA, United Kingdom}

\author{Christoph Gadermaier}
\affiliation[Milano]
{Dipartimento di Fisica, Politecnico di Milano, Piazza Leonardo da Vinci 32, 20133 Milano, Italy}

\author{Giulio Cerullo}
\affiliation[Milano]
{Dipartimento di Fisica, Politecnico di Milano, Piazza Leonardo da Vinci 32, 20133 Milano, Italy}

\author{Stefano Dal Conte}
\affiliation[Milano]
{Dipartimento di Fisica, Politecnico di Milano, Piazza Leonardo da Vinci 32, 20133 Milano, Italy}
\email{stefano.dalconte@polimi.it}

\title{Electrical Control of Ultrafast Trion Dynamics in Single-Layer Transition Metal Dichalcogenide Transistors}


\begin{document}



\newpage

\begin{abstract}

In two-dimensional semiconducting transition metal dichalcogenides (TMDs), strong quantum confinement and reduced dielectric screening lead to tightly bound excitons and robust many-body physics including excitonic complexes, such as trions. Understanding the temporal evolution of such complexes following optical excitation and their response to external stimuli is essential for realizing their potential in optoelectronic applications. Here, we use broadband femtosecond transient absorption microscopy to investigate the influence of electrostatic doping \textit{via} the field-effect on the ultrafast dynamics of trions in single-layer WS$_2$ and WSe$_2$. Near charge neutrality, we observe the transient all-optical formation of trions which manifests as a photoinduced absorption that builds up on a femtosecond timescale. For increasing electron doping densities however, we demonstrate a continuously tunable rise time of the trion signal from the picosecond to the femtosecond regime as a result of the competition between the photoinduced trion formation and increased bleaching of the trion ground-state absorption. Our findings elucidate the processes that govern the out-of-equilibrium optical response of excitons and trions in TMDs, providing insights into the fundamental properties of these materials on ultrafast timescales.

\end{abstract}


\newpage

\section{Introduction}

Transition metal dichalcogenides (TMDs) are layered materials which become direct bandgap semiconductors in the single-layer (1L) limit \cite{Mak2010}. Their quasi two-dimensional structure results in strong quantum confinement and reduced dielectric screening, allowing the formation of strongly bound electron-hole pairs, i.e. excitons, with large binding energies of the order of hundreds of meV \cite{Chernikov2014}. Such strong interactions also give rise to interesting many-body physics and enable stabilization of multi-particle excitonic complexes such as trions \cite{Mak2013,Rosa2025,Palacios-Berraquero2016}, biexcitons \cite{You2015,Mostaani2023}, charged-biexcitons \cite{Barbone2018}, and excited Rydberg states \cite{Arora2019}. Understanding how many-body phenomena contribute to both the equilibrium and out-of-equilibrium optical response of TMDs is crucial for understanding the fundamental properties of these materials and their potential use in optoelectronic devices.

Femtosecond transient absorption (TA) spectroscopy has been used to investigate the temporal evolution of important processes relevant to excitons in TMDs \cite{DalConte2020,Trovatello2020,DalConte2015,Pogna2016,Sayers2023}, including the role of many-body excitonic complexes \cite{Genco2023,Trovatello2022}. In particular, three-particle complexes consisting of an exciton bound to an additional charge carrier, i.e. trions, have important consequences for the out-of-equilibrium response of TMDs. A common interpretation of TA experiments includes the assumption of a trion contribution to the transient spectra, which is needed to fully explain the lineshape and decay dynamics \cite{Trovatello2022,Sayer2023}. However, due to the relatively small energy difference of $\sim$ 20-40 meV between the trion and exciton resonances \cite{Mak2013,Arora2019}, their spectral signatures are often convoluted \cite{Austin2024}, making it challenging to resolve their individual dynamics without extremely clean samples, and the ability to control the initial equilibrium carrier density via doping. Electrostatic gating of single-layer TMDs via the field-effect offers a fully tunable and reversible approach \cite{Radisavljevic2011,Ross2013,Cadore2024,Kwak2022,Rosa2025}, reaching carrier densities of $\sim$ 10$^{12}$ cm$^{-2}$ \cite{Chernikov2015}. This allows the modification of exciton resonances through bandgap and binding energy renormalization, as well as control over neutral and charged excitonic complexes \cite{Chernikov2015,Courtade2017,Wang2017,Chen2018,Ye2018,Wang2019}.

Here, we investigate the transient optical response of electrostatically gated 1L-WS$_2$ and 1L-WSe$_2$ incorporated into field-effect transistor (FET) devices. The 1L-TMD layers are encapsulated in hexagonal boron nitride ($h$BN) and experiments are performed at $T$ = 8 K, which significantly narrow the exciton and trion linewidths towards the homogeneous limit \cite{Ajayi2017}, allowing their spectral contributions to be resolved. We utilize broadband femtosecond TA microscopy with high spatial ($\sim$ 3 \um) and temporal ($\leq$ 150 fs) resolution in order to track the exciton and trion dynamics in different doping regimes by controlling the applied back-gate voltage.

In the absence of significant $n$-type doping, we access the neutral regime, where we observe the all-optical pump-induced trion formation effect, which appears as a photoinduced absorption signal on ultrafast timescales of $\leq$ 150 fs. For increasing doping density, there is a continuous transition from the photoinduced absorption towards a dominant photobleaching signal due to the increasing initial trion population in the ground state. At intermediate doping, the convolution of these two effects results in a markedly slow \textit{effective} rise time of the trion signal of up to $\sim$ 1 ps. Upon reaching sufficiently high $n$-type doping, photobleaching dominates and the trion signal displays an ultrafast \textit{effective} rise time of $\leq$ 150 fs. Hence by controlling the applied gate voltage, we demonstrate complete control of the dynamics related to the trion TA signal in 1L-TMDs, including a tunability of the effective rise time over one order-of-magnitude.

Our results provide an explanation for the wide range of timescales reported in the literature for trion formation in 1L-TMDs \cite{Singh2016PRB,Jeong2020,Wang2021a,Genco2023}, which we suggest are due to variations in the intrinsic doping density arising from natural sample defect concentrations \cite{Komsa2012,Zhou2013,Lin2016,Sayers2020,Rivera2021}, and compounded by differing preparation methods, substrate interactions, and exposure to the environment. 


\newpage

\section{Results \& Discussion}

FET devices based on 1L-WS$_2$ and 1L-WSe$_2$ were fabricated using dry transfer \cite{Castellanos-Gomez2014,Purdie2018}, where the TMD layer acts as the semiconducting channel. 1L flakes were obtained by micromechanical cleavage from bulk crystals synthesized by flux zone growth \cite{Tongay2015}, and identified using optical microscopy\cite{Casiraghi2007}. The TMD layers are fully encapsulated by top and bottom layers of $h$BN \cite{Taniguchi2007}, and placed on SiO$_2$/Si substrates. This configuration provides a uniform dielectric environment and reduces disorder-induced inhomogeneous broadening, resulting in significantly narrower optical linewidths \cite{Genco2023,Cadiz2017} and improved charge transport properties \cite{Ryu2024}. For simultaneous \textit{in-situ} optical and electrical measurements, the samples were mounted inside a low vibration closed-cycle cryostat with the temperature maintained at $T$ = 8 K. Electrical feedthroughs allow control of the applied gate-source voltage (\Vg) of the FET sample.

\begin{figure}[H]
    \includegraphics[width=0.5\linewidth]{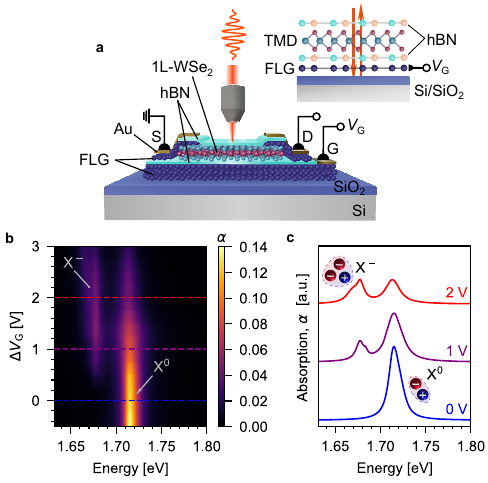}
    \caption{\textbf{Gate-tunable optical properties of 1L-WSe$_2$.} \textbf{a.} Schematic of the 1L-WSe$_2$ FET device probed by simultaneous \textit{in-situ} electrical and optical spectromicroscopy. \textbf{b.} Absorbance as a function of applied gate voltage, \Vg, obtained using a TMM computation of the measured reflectance contrast. The dashed lines indicate spectra at selected \Vg as shown in panel c. Absorption peaks corresponding to the neutral exciton, X$^0$ and negatively-charged trion, X$^-$ resonances are labeled. \textbf{c.} Selected doping regimes in which the absorption spectra can be classified based on the dominant exciton or trion absorption; the \textit{neutral} regime (0 V) in which only the neutral exciton is found, the \textit{intermediate} regime which is electron doped but exciton-dominated (1 V), and the \textit{strong} doping regime which is trion-dominated (2 V).}
    \label{fig:f1-spectra}
\end{figure}

In the 1L-WS$_2$ device, the Si/SiO$_2$ substrate acts as a global back-gate, with the Si/SiO$_2$ and bottom $h$BN layer acting as gate dielectrics. In the 1L-WSe$_2$ device, an additional layer consisting of few-layer graphene (FLG) is added between the $h$BN and the Si/SiO$_2$, which serves as a local gate electrode (G), as shown in Figure~\ref{fig:f1-spectra}\textbf{a}. In this configuration, only the bottom $h$BN layer acts as the gate dielectric, enabling more efficient electrostatic control and higher doping densities for lower \Vg. Finally, FLG flakes are used to contact the TMD layer, which act as source (S) and drain (D) electrodes in both devices, allowing \textit{in-situ} monitoring of the device performance with reduced contact resistance \cite{Cadore2024}. Further details of the sample fabrication are provided in the Methods section of the Supporting Information. Schematics of the device architectures are reported in Figure S1 and optical characterization in Figure S2.

To verify the performance of the FET devices, we measure their current–voltage characteristics. As previously reported for WSe$_2$-based transistors \cite{Wang2018}, we find that the 1L-WSe$_2$ device exhibits ambipolar behavior. In contrast, the 1L-WS$_2$ device shows $n$-type behavior \cite{Sebastian2021, Iqbal2015}, with a small positive drain current even at \Vg = 0 V, indicating intrinsic electron doping. This effect has been attributed to defects, particularly chalcogen deficiencies resulting from the growth process of the bulk material \cite{Komsa2012,Zhou2013,Sayers2020}. The electrical characteristics of both devices are reported in Figure S1 of the Supporting Information.

\subsubsection{Trion dynamics in the neutral and electron-doped regimes of 1L-WSe$_2$.}

We start by investigating the equilibrium optical properties of the 1L-WSe$_2$ device by reflectance contrast (RC) spectroscopy \cite{Genco2023} at $T$ = 8 K as detailed in the Methods section of the Supporting Information, and illustrated in Figure~\ref{fig:f1-spectra}\textbf{a}. The absorbance was then computed from the measured RC spectrum using a transfer matrix method (TMM) analysis \cite{Raja2019}. 

The applied \Vg is used to control the doping level of the TMD layer via the field-effect by injecting electrons for positive voltages (\Vg $>$ 0), equivalently shifting the chemical potential to higher energies. The \Vg-dependent absorbance of the sample is shown in Figure~\ref{fig:f1-spectra}\textbf{b} and Figure~\ref{fig:f1-spectra}\textbf{c}. For zero applied voltage (\Vg = 0 V), we observe a single absorption peak around $\sim$ 1.72 eV, corresponding to the neutral A exciton \cite{Liu2020, Schmidt2016, Wagner2020} and labeled X$^0$. We define this as the \textit{neutral} doping regime due to the absence of charged excitonic species. By applying an increasing positive voltage (\Vg > 0), and thereby increasing the electron doping, a peak associated with the negatively-charged trion, labeled X$^-$, emerges at $\sim$ 1.67 eV \cite{Courtade2017, Ye2018} as neutral excitons bind to charge carriers. The two peaks resolved within the X$^{-}$ feature (see Figure~\ref{fig:f1-spectra}\textbf{c}) are attributed to the trion fine structure corresponding to the spin-singlet and triplet states \cite{Plechinger2016}. Based on the absorption spectra shown in Figure~\ref{fig:f1-spectra}\textbf{c}, we identify three distinct doping regimes that can be classified by the relative intensities of the observed exciton and trion features; the \textit{neutral} regime (\Vg = 0 V) in which only the neutral exciton is found, an \textit{intermediate} regime in which there is appreciable electron doping but the spectrum is exciton-dominated (\Vg = 1 V), and a \textit{strong} doping regime in which the spectrum is trion-dominated (\Vg = 2 V).

We proceed by performing ultrafast spectroscopy of the 1L-WSe$_2$ device as a function of \Vg to investigate the dynamics of excitons and trions in each doping regime. Measurements were performed using a broadband femtosecond TA microscopy setup \cite{Genco2023,Sayers2023}, as detailed in the Methods section of the Supporting Information, with a spatial and temporal resolution of $\sim$ 3 \um and $\leq$ 150 fs, respectively. Owing to the experimental geometry, we refer to the measured transient signal as a differential reflectivity ($\Delta R/R$). However, due to the relative transparency of the sample layers, it actually corresponds to a double transmission, as illustrated in Figure~\ref{fig:f1-spectra}\textbf{a}. Hence, the measured signal here is analogous to the differential transmissivity ($\Delta T/T$) in traditional TA experiments. From the reflectance contrast in Figures~\ref{fig:f1-spectra}\textbf{b} and \textbf{c}, we see that the optical absorption is determined predominantly by the 1L-WSe$_2$ layer. Therefore, we interpret the transient differential reflectivity, $\Delta R/R$ primarily in terms of photoinduced changes in the absorption features of WSe$_2$ where a negative $\Delta R/R$ signal corresponds to an increase in absorption, i.e. a photoinduced absorption (PA), while a positive $\Delta R/R$ signal corresponds to a reduced absorption, i.e. a photobleaching (PB).

\begin{figure}[H]
    \includegraphics[width=1.0\linewidth]{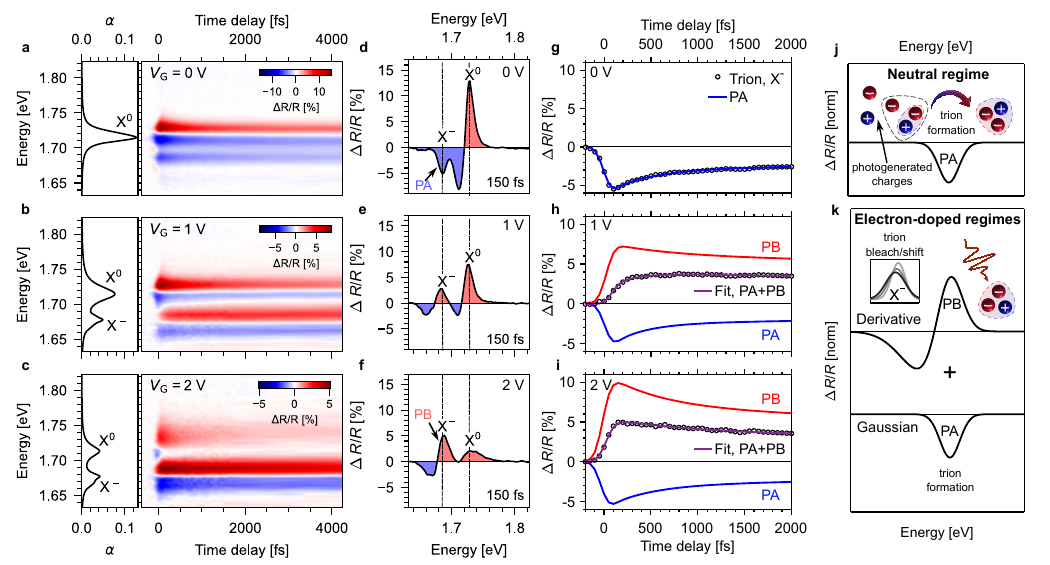}
    \caption{\textbf{Out-of-equilibrium exciton and trion dynamics in distinct doping regimes of 1L-WSe$_2$.} \textbf{a.} - \textbf{c.} Absorbance (left) and differential reflectivity map, $\Delta R/R$ (right) as a function of time delay and probe energy in the \textit{neutral} (\Vg = 0 V), \textit{intermediate} (\Vg = 1 V) and \textit{strong} doping (\Vg = 2 V) regimes. \textbf{d.} - \textbf{f.} Transient spectra at 150 fs time delay in each doping regime, showing the characteristic spectral signatures of exciton (X$^0$) and trion (X$^-$) features. The trion PA and PB features are highlighted, and the dashed vertical line shows that they occur at the same energy. \textbf{g.} - \textbf{i.} Dynamics of the X$^-$ signal (dots) for each regime, together with a fit (solid lines) to the total signal at the X$^-$ resonance using a model based on the sum of degenerate PA (blue) and PB (red) signals according to Equation~\ref{eq:model}. \textbf{j.} In the \textit{neutral} regime, photogenerated charges bind to excitons to form trions, resulting in PA. \textbf{k.} In the \textit{electron-doped} regimes, trions are already present in the ground state, and the pump induces a transient modification of the trion absorption, resulting in a derivative-like shape with positive PB at the trion energy. This process occurs simultaneously with the PA corresponding to trion formation.}
    \label{fig:f2-regimes}
\end{figure}

Figure~\ref{fig:f2-regimes} compares the temporal evolution of the transient $\Delta R/R$ spectra measured in the three doping regimes at \Vg = 0, 1 and 2 V, with corresponding equilibrium absorption reported in Figures~\ref{fig:f2-regimes}\textbf{a}, \textbf{b} and \textbf{c} (left panel), respectively. Photoexcitation is provided by the pump with photon energy $\sim$ 1.88 eV and fluence $\sim$ 6.5 \uJcm. In the \textit{neutral} regime (\Vg = 0 V), we find that a negative PA signal emerges at the trion energy, as shown in Figure~\ref{fig:f2-regimes}\textbf{a} (right panel). Together with the fact that no trion signal is observed in the equilibrium absorption spectrum (left panel), this suggests a photoinduced charge generation, leading to trion formation, which manifests as a PA signal. Similar photoinduced trion absorption responses have been recently observed in WSe$_2$ \cite{Jeong2020,Genco2025} and in other systems, such as carbon nanotubes \cite{Santos2011}. By comparison, the \textit{intermediate} (\Vg = 1 V) and \textit{strong} (\Vg = 2 V) doping regimes shown in Figure~\ref{fig:f2-regimes}\textbf{b} and Figure~\ref{fig:f2-regimes}\textbf{c}, which are characterized by the presence of a trion resonance in the equilibrium absorption (left panels), exhibit a different transient response (right panels) with respect to the neutral regime. The signal at the trion resonance energy is an overall positive PB, suggesting that the trion response depends on whether the charges are photogenerated or electrically-injected.

An explanation for the observed difference between doping regimes is given in the following and attributed to the specific pathways responsible for the trion signal. In the \textit{neutral} regime, the pump initially creates an exciton population within the first tens of femtoseconds \cite{Trovatello2020}, while direct charge photogeneration is not expected to be significant for our pump photon energy slightly above the neutral A exciton resonance \cite{Kozawa2014}. Subsequently, but still on an ultrafast timescale, a fraction of the exciton population dissociates into free carriers \cite{Borzda2015}, which then bind to the ground state excitons to form trions. We therefore interpret the pure PA signal obtained at \Vg = 0 V as a direct signature of the all-optical formation of trions. In the \textit{intermediate} and strong \textit{doping} regimes, electrically-injected charges are already present within the material, as evidenced by the trion resonance observed in the equilibrium absorption spectrum. Therefore, the pump induces a transient modification of the trion absorption peak, resulting in a derivative-like shape with a positive PB at the trion energy. This is similar to the effect observed previously for the neutral exciton under near-resonant excitation \cite{Trovatello2022}.

We now consider the temporal dynamics of the rising signal associated with exciton and trion species in each doping regime, as shown in Figures~\ref{fig:f2-regimes}\textbf{g} - \textbf{i}. The dynamics are extracted by spectrally averaging the signal around the center resonance of each species with a width of $\sim$ 8 meV, in order to account for small spectral shifts and improve the signal-to-noise ratio. In the \textit{neutral} regime (Figure~\ref{fig:f2-regimes}\textbf{g}), we find that the rise times of both the exciton and trion signals are pulsewidth-limited, i.e. faster or equal to our instrument response function. This suggests that the all-optical formation of trions, which appears as a negative PA signal, is an ultrafast process occurring on a sub-150-fs timescale. In the \textit{intermediate} doping regime, however, where there is an overall positive PB associated with trions, the rise time appears much slower, with the signal continuing to increase up to $\sim$ 1 ps. In the \textit{strong} doping regime, the PB signal of the trion forms once again on an ultrafast timescale, within our 150-fs instrument response function. Considering that the trion signals rise on ultrafast timescales in both the \textit{neutral} and \textit{strong} doping regimes, we attribute the slower apparent rise at \textit{intermediate} doping (\Vg = 1 V) to the superposition of the two mechanisms. These generate TA signals at the same energy, i.e., at the trion resonance, but with opposite sign and different decay dynamics, as highlighted by the vertical dashed line in Figures~\ref{fig:f2-regimes}\textbf{d - f}. This results in an \textit{effective} slow rise of the trion PB signal, which may previously have been interpreted as a slow trion formation process \cite{Genco2023, Singh2016PRB}. Our results indicate that both mechanisms occur simultaneously, with the overall trion signal appearing as negative PA or positive PB depending on which mechanism dominates at a given doping level.
 
To support this hypothesis, we fit the trion dynamics using a model that considers the superposition of negative PA and positive PB signals, each described by an exponential rise followed by a bi-exponential decay:

\begin{equation}
\frac{\Delta R}{R}(t) = IRF(t)*\left[f^{PB}(t)-f^{PA}(t)\right],
\end{equation}
with
\begin{equation}
\label{eq:model}
f^{PB(PA)}(t)=\left(1+e^{-\frac{t}{\tau_R^{PB(PA)}}}\right)\times H(t)\times\left(A_1^{PB(PA)}e^{-\frac{t}{\tau_1^{PB(PA)}}}+A_2^{PB(PA)}e^{-\frac{t}{\tau_2^{PB(PA)}}}\right),
\end{equation}
where IRF is the instrument response function, $\tau_R$ is the rise time, $H$ is a Heaviside function centered at $t$ = 0, $\tau_{1}$ and $\tau_{2}$ are the decay time constants, and $A_{1}$ and $A_{2}$ are their relative amplitudes.

As shown by the fit in Figure~\ref{fig:f2-regimes}\textbf{g}, the \textit{neutral} regime is described by a pure PA signal, i.e. with the PB contribution set to zero in Equation 1. The pure PA is then used as a starting point to inform the fitting procedure for the \textit{intermediate} and \textit{strong} doping regimes as shown in Figure~\ref{fig:f2-regimes}\textbf{h} and Figure~\ref{fig:f2-regimes}\textbf{i}, which include both PA (blue) and PB (red) contributions. The model reproduces the experimental data across all three doping regimes, and suggests that the observed transient signal at the trion energy can be appropriately described a superposition of trion absorption PB associated with electrically-injected charges and PA associated with trion formation from photogenerated charges. Both contributions arise on ultrafast timescales.

\subsubsection{Electrical control of the effective trion dynamics in 1L-WS$_2$.}

We further investigate the observed effect by studying the equilibrium and out-of-equilibrium optical properties of the 1L-WS$_2$ device. Having already established distinct doping regimes in 1L-WSe$_2$, we now focus on the dependence of the dynamics within a narrower range of $n$-type doping.

\begin{figure}[H]
    \includegraphics[width=0.5\linewidth]{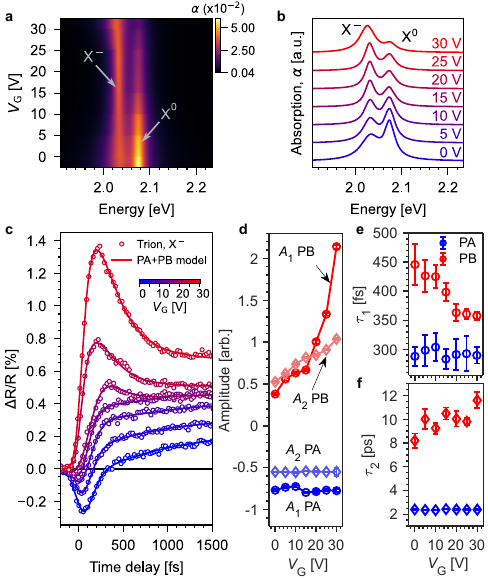}
    \caption{\textbf{Electrical control of the trion dynamics in 1L-WS$_2$.} \textbf{a.} Absorbance as a function of \Vg, obtained using a TMM computation of the reflectance contrast. \textbf{b.} Absorbance spectra at selected \Vg, corresponding to the doping densities investigated by ultrafast spectroscopy. \textbf{c.} Trion, $X^{-}$ dynamics (dots) at various \Vg, together with a fit (solid lines) using Equation~\ref{eq:model}. \textbf{d-f} Fit parameters as a function of \Vg for the PA (blue) and PB (red) components for \textbf{d.} amplitudes $A_{\mathrm{1}}$ and $A_{\mathrm{2}}$, \textbf{e.} first decay, $\tau_{\mathrm{1}}$ and \textbf{f.} second decay, $\tau_{\mathrm{2}}$ time, respectively.}
    \label{fig:f3-dependence}
\end{figure}

Figure~\ref{fig:f3-dependence}\textbf{a}-\textbf{b} shows the absorbance as a function of \Vg obtained by reflectance contrast spectroscopy. For \Vg = 0 V, we observe a strong absorption peak due to the neutral A exciton (X$^0$) resonance at $\sim$ 2.08 eV, while on the low energy side there is a weaker absorption at $\sim$ 2.04 eV which we attribute to the negatively charged trion (X$^-$) \cite{Plechinger2015, Arora2019}. Observation of the X$^-$ resonance at \Vg = 0 V is fully consistent with the natural $n$-type doping found by electrical measurements (see Supporting Information, Figure S1), as discussed previously. By applying an increasing positive \Vg, we inject electrons, resulting in an increase of the X$^-$ absorption and a slight reduction and broadening of the X$^0$ absorption, eventually leading to a spectrum dominated by X$^-$ for \Vg $\geq $ 30 V.

Figure~\ref{fig:f3-dependence}\textbf{c} shows the \Vg-dependent trion dynamics of the 1L-WS$_2$ device measured by TA microscopy following photoexcitation with pump photon energy $\sim$ 2.36 eV and fluence $\sim$ 10 \uJcm. The corresponding set of TA maps and spectra are provided in the Supporting Information (Figure S3). The optical absorption spectra in Figure~\ref{fig:f3-dependence}\textbf{b} indicate that the neutrality point is never reached in this device, accordingly; we do not expect to observe pure trion PA signal, like in the 1L-WSe$_2$ device. Starting from an electron-doped but exciton-dominated regime in the range from \Vg = 0 V to 10 V (see Figure \ref{fig:f3-dependence}\textbf{b}), we observe an early negative PA signal, followed by a delayed positive PB signal. At higher doping (\Vg $\geq$ 15 V), where the equilibrium absorption is trion-dominated (see Figure~\ref{fig:f3-dependence}\textbf{b}), the PB signal becomes more prominent, eventually overshadowing the PA signal. This indicates that the photoinduced PA due to photogenerated electrons and holes coexists with a PB of ground state trions, whose magnitude depends on the doping level. In the intermediate range from \Vg = 10 V to 15 V, the dominant PB displays a slow \textit{effective} rise time of the order of picoseconds, which then transforms into an ultrafast rise time for \Vg $\geq$ 20 V, in full agreement with the effect seen in 1L-WSe$_2$. Natural $n$-type doping persists in the majority of TMDs, often because of sample defects such as chalcogen vacancies \cite{Lin2016,Sayers2020,Rivera2021}. Therefore, we suggest that the substantial variability in trion-related spectral features observed in previous TA experiments \cite{Austin2024} may reflect variations in sample defect concentration, and hence intrinsic doping density, compounded by different sample preparation methods and environments. Indeed, TA experiments on naturally-doped 1L-TMDs, i.e. without extrinsic doping control, have reported both slow \cite{Singh2016PRB,Genco2023} and fast \cite{Jeong2020,Wang2021a} trion signal formation over timescales from hundreds of femtoseconds to a few picoseconds, a range comparable to the dynamics that we observe in Figure~\ref{fig:f3-dependence}.

We then fit the trion dynamics in 1L-WS$_2$ using the model that considers the superposition of PA and PB signals, as shown in Figure \ref{fig:f3-dependence}\textbf{c}. The \Vg dependence of the fitting parameters is reported in Figures~\ref{fig:f3-dependence}\textbf{d} - \textbf{f}. The fit indicates that, similarly to 1L-WSe$_2$, the TA signal at the trion resonance energy in 1L-WS$_2$ is a superposition of PB of the trion absorption already present in the ground state due to electrically-injected charges and PA arising from pump-induced trion formation associated with photogenerated charges. The latter are likely a small fraction of the total photogenerated excitons, since in 1L-TMDs efficient charge photogeneration is observed only for excitation far above the quasiparticle gap \cite{Kozawa2014,Handa2024}. We expect the PB signal to scale with the number of injected charges, and hence to increase with \Vg, while the PA should remain approximately constant since the photogenerated charges depend on the pump intensity which was fixed. Consistent with this expectation, the fits in Figure~\ref{fig:f3-dependence}\textbf{d} show that the PB amplitude increases rapidly with \Vg, particularly of the fast component $A_1$, while the PA amplitude remains essentially constant. Consequently, the PB and PA signals dominate in the high and low doping regimes, respectively. At intermediate doping, the PA decays faster than the PB, and therefore dominates only during the first few hundred femtoseconds after photoexcitation. The overall signal then changes sign as the PB contribution becomes dominant.

As shown in Figures~\ref{fig:f3-dependence}\textbf{d} - \textbf{f}, the PB dynamics, arising from the pump-induced modification of the trion resonance due to many-body effects and Pauli blocking \cite{Pogna2016,Trovatello2022}, depends on the injected charge density. The first decay, $\tau_1$ becomes faster for increasing electron density, which may reflect more effective Coulomb screening and increased electron-electron scattering rates, which cause the photoinduced perturbation of the trion resonance, and its associated energy shift, to relax more rapidly. By contrast, the second decay, $\tau_2$, increases with electron density, possibly reflecting suppressed radiative recombination due to phase-space filling within the Fermi sea, reduced trap-assisted recombination due to screening of charged defects, or a phonon bottleneck \cite{Wang2021b,Wang2023}.


\section{Conclusion}

We investigated the ultrafast dynamics of trions in 1L-WS$_2$ and 1L-WSe$_2$ using broadband femtosecond TA microscopy combined with \textit{in-situ} control of the electron doping level via electrostatic gating. Our results show that the non-equilibrium trion response reflects contributions from both resident carriers, arising from intrinsic or gate-induced doping, and photogenerated carriers produced by neutral-exciton dissociation. Near charge neutrality, photogenerated charge carriers result in the all-optical formation of trions, observed as a pure photoinduced absorption (PA) with negative TA signal. For significant electron doping, the large number of free charges already available in equilibrium means that the dominant response is photobleaching (PB) of the ground-state trion absorption with positive TA signal. By increasing the doping density, we observe a transition from pure PA to a dominant PB. In both cases, the associated trion signal forms on an ultrafast sub-150-fs timescale. At intermediate doping however, the superposition of these two concurrent transient signals with opposite sign and different decay dynamics, results in an \textit{effective} slow rise time of the dominant trion PB of the order of $\sim$ 1 ps. Electrostatic gating therefore tunes the apparent rise time of the trion signal continuously from the femtosecond to the picosecond regime, without implying that the underlying trion formation itself becomes slower. Our results provide an explanation for the wide range of trion spectral signatures and formation times reported from TA experiments on TMDs, which we attribute to variations in the intrinsic doping of the source material. These fundamental insights clarify our understanding of exciton–charge interactions in two-dimensional semiconductors, and provide a basis for controlling their ultrafast optical response in future optoelectronic devices.


\begin{acknowledgement}

The authors thank G. Romano for technical assistance, and O. Dogadov for useful discussions. The authors acknowledge funding from the European Horizon EIC Pathfinder Open programme under grant agreement No. 101130384 (QUONDENSATE), the EU Horizon 2020 research and innovation programme under the Marie Skłodowska-Curie grant agreement No. 956813, the MUSA (Multilayered Urban Sustainability Action) project by NextGenerationEU, the EU Graphene Flagship, ERC grants Hetero2D, GIPT, EU grants Graph-X, CHARM, Elegance, 2DADDICT, PIXEurope, and EPSRC grants EP/K01711X/1, EP/K017144/1, EP/N010345/1, EP/L016087/1, EP/V000055/1, EP/X015742/1.

\end{acknowledgement}

\begin{suppinfo}

Details of sample preparation and experimental methods, optical and electrical characterization, transient absorption maps and spectra for 1L-WS$_2$.

\end{suppinfo}


\section{Author contributions}

I.L., C.J.S. and F.G. performed the experiments with assistance from A.G and L.A. The experimental data was analyzed by I.L. and C.J.S. Samples of WSe$_2$ were prepared and characterized by N.P. and L.A. Samples of WS$_2$ were prepared and characterized by J.A.K., A.R.C., B.L.T.R., and E.M.A. High-quality $h$BN was provided by K.W. and T.T. The manuscript was written by C.J.S. and I.L. All authors contributed to scientific discussions and reviewing of the manuscript. R.S., C.G., A.C.F., G.C., and S.D.C. supervised the project.

\section{Notes}

The authors declare no competing financial interest.





\section*{Supplementary material}

# Supporting Information for: Electrical Control of Ultrafast Trion Dynamics in Single-Layer Transition Metal Dichalcogenide Transistors.


Irantzu Landa,[†] Charles J. Sayers,[*,†] Francesco Gucci,[†] Armando Genco,[†] Nikil Paithankar,[‡] Luca Anzi,[‡] Roman Sordan,[‡] James A. Kerfoot,[¶] Alisson R. Cadore,[¶,⊥] Barbara L. T. Rosa,[¶] Evgeny M. Alexeev,[¶] K. Watanabe,[§] T. Taniguchi,[§] S. Tongay,[∥] Andrea C. Ferrari,[¶] Christoph Gadermaier,[†] Giulio Cerullo,[†] and Stefano Dal Conte[*,†]

†*Dipartimento di Fisica, Politecnico di Milano, Piazza Leonardo da Vinci 32, 20133 Milano, Italy*

‡*L-NESS, Dipartimento di Fisica, Politecnico di Milano, Via Anzani 42, 22100 Como, Italy*

¶*Cambridge Graphene Centre, University of Cambridge, 9 JJ Thomson Avenue, Cambridge CB3 0FA, United Kingdom*

§*Research Center for Functional Materials, Transport and Energy, National Institute for Materials Science, Tsukuba, 305-0044, Japan*

∥*School for Engineering of Matter, Transport and Energy, Arizona State University, Tempe, 85287, AZ, USA*

⊥*Brazilian Nanotechnology National Laboratory, Brazilian Center for Research in Energy and Materials, Campinas, São Paulo 13083-200, Brazil*

E-mail: charles.sayers@polimi.it; stefano.dalconte@polimi.it

# 1 Methods

## 1.1 Sample preparation

Field-effect transistor (FET) devices based on single-layer (1L) semiconducting transition metal dichalcogenides (TMDs) were fabricated by assembling layered material heterostructures. Bulk hexagonal boron nitride (*h*BN) was prepared by high-pressure Ba-BN synthesis,[1] while bulk TMD crystals were prepared using flux zone growth[2] and graphite crystals were sourced from NGS.

1L-TMD flakes were obtained by micromechanical cleavage onto different substrates, chosen to either enhance the yield of 1L-TMD flakes, or aid the identification of flakes using optical microscopy in the case of few-layer graphene (FLG) and *h*BN. Multilayer *h*BN flakes were deposited onto 90 nm $SiO_2$/Si and identified using optical microscopy.[3] FLG flakes were deposited on 285 nm $SiO_2$/Si and identified by optical microscopy, with their thicknesses estimated from optical contrast. 1L-TMD flakes were prepared on A8-PMMA and identified using optical and photoluminescence (PL) microscopy. 90 nm $SiO_2$/Si was used for *h*BN exfoliation to increase the lower contrast of thin *h*BN flakes, while 285 nm $SiO_2$/Si was used for FLG, since it offers sufficient contrast to identify and discriminate between 1L and 2L flakes.

The 1L-TMD FET devices were prepared *via* a dry transfer process.[4,5] First, a polycarbonate stamp is placed on a micromanipulator stage coupled to an optical microscope and used to align and pick up the top hBN, FLG, 1L-TMD, and bottom hBN. To form the final device, the entire stack is then brought into contact with 285 nm $SiO_2$/Si on a heated stage at 165°C before increasing the temperature to 180°C to melt the polycarbonate and promote the mechanical removal of trapped contaminants.[5] The polycarbonate film is washed away by immersion in chloroform for 30 mins and ethanol for 5 mins. Cr/Au electrodes to the FLG flakes are defined by using direct write optical lithography (Microtech), thermal evaporation of Cr(5 nm)/Au(50 nm) and lift off in acetone.

Schematics of the device architectures are shown in Figure S1**a** and Figure S1**c** together with optical microscope images for the 1L-$WSe_2$ and 1L-$WS_2$ samples, respectively. Gold (Au) electrodes were patterned for the source (S), drain (D), and gate (G) terminals and connected to the TMD channels using FLG. In the 1L-$WS_2$ device, the $SiO_2$/Si substrate acted as a global back gate, while in the 1L-$WSe_2$ device, an additional FLG layer acted as a local back gate. In both devices, the active TMD layers were fully encapsulated by top and bottom *h*BN flakes.

For simultaneous *in-situ* optical and electrical measurements, the devices were mounted inside an ultra low vibration closed-cycle cryostat and the temperature maintained at $T = 8$ K. Electrical feedthroughs allowed control of the applied gate-source voltage ($V_{\mathrm{G}}$ ).

## 1.2 Reflectance contrast spectroscopy

Reflectance contrast (RC) spectroscopy was performed using a white light supercontinuum generated in a sapphire plate from the laser fundamental of a Ti:Sapphire system (Coherent Libra, 2 kHz). The white light was focused onto the sample surface using an achromatic objective lens, resulting in a spot size of $\sim 3$ µm . The incident power was chosen to match the probe fluence used in the transient absorption experiments described in the following subsection. The RC spectrum was calculated by $RC = (R_{\mathrm{sub}} - R_{\mathrm{sample}})/R_{\mathrm{sub}}$, where $R_{\mathrm{sample}}$ is the reflectance of the total sample stack including the TMD layer i.e. *h*BN-TMD-*h*BN-Si/$SiO_2$, while $R_{\mathrm{sub}}$ is a reference spectrum of a portion of the sample which does not contain the TMD layer. The absorbance was computed from the measured RC spectrum using a TMM analysis.[6]

## 1.3 Optical pump-probe microscopy

Broadband femtosecond transient absorption microscopy experiments were performed using a custom setup based on a Ti:sapphire laser system, as described previously.[7,8] The pump was generated using a non-collinear optical parametric amplifier, and the output was selected

with a bandpass filter. The probe was was generated by focusing the laser fundamental into a sapphire plate to produce a white-light supercontinuum. Pump and probe beams were focused collinearly onto the sample with a diameter of $\sim 5$ and 3 µm respectively. The overall temporal resolution of this configuration is $\leq 150$ fs. Cross-polarization was used to avoid scattering artifacts. The setup operates in backscattering geometry, whereby the reflected probe is dispersed onto a high-sensitivity CCD camera and the differential reflectance, $\Delta R/R = (R_{\text{pumpON}} - R_{\text{pumpOFF}})/R_{\text{pumpOFF}}$ of the entire sample stack is measured as a function of pump-probe delay using a mechanical delay line.

# 2 Device characterization

## 2.1 Electrical properties of the FETs

We investigated the electrical properties of the TMD-based FET devices by measuring the drain current, $I_{\text{D}}$ as a function of applied gate-source voltage, $V_{\text{GS}}$ at room temperature. In the main text, the gate-source voltage is simply referred to as the gate voltage, $V_{\text{G}}$ . As shown in Figure S1**b**, the 1L-$WSe_2$ device exhibits a strong *p*-type conduction which is expected for $WSe_2$, but with an ambipolar behavior[9] evidenced by the signal at positive $V_{\text{GS}}$ seen in the inset. In contrast, as shown in Figure S1**d**, the 1L-$WS_2$ device exhibits expected *n*-type conduction[10,11] and no ambipolarity. The negative threshold voltage of the device indicates an intrinsic electron doping.

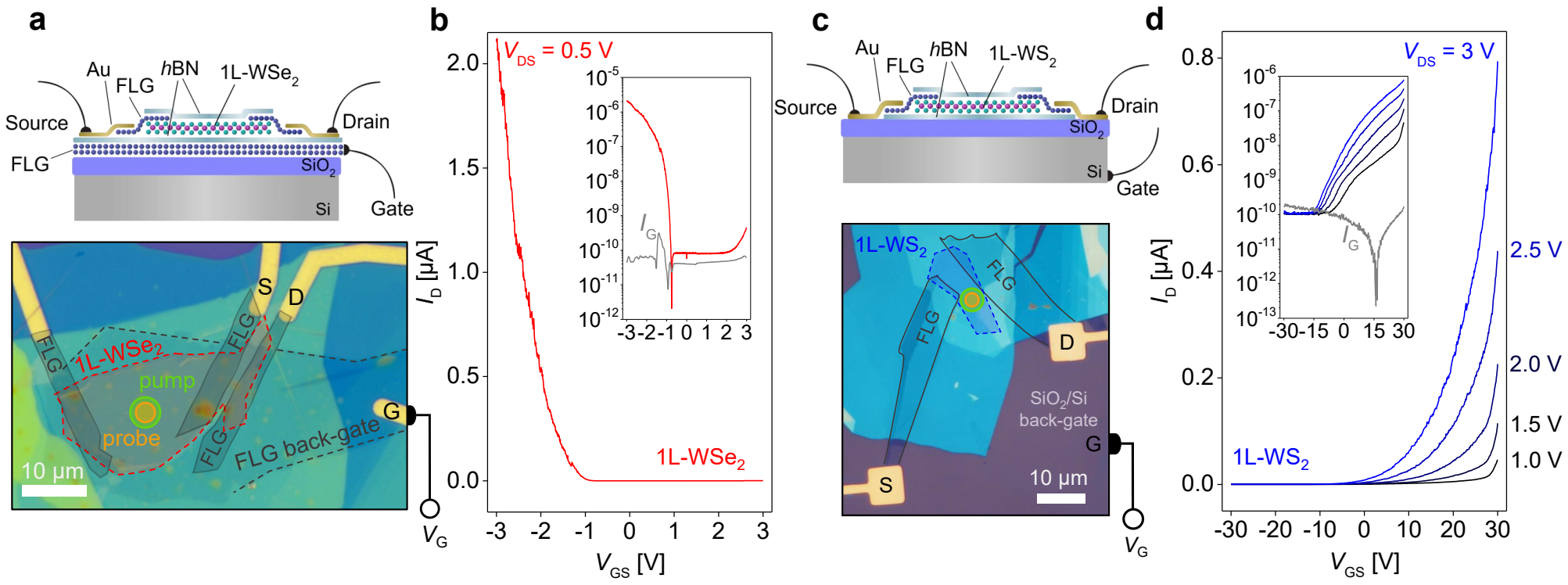


Figure S1: **Device architecture and electrical properties of the 1L-$WSe_2$ and 1L-$WS_2$ FETs**. (**a**) Schematic (top) of the 1L-$WSe_2$ device architecture with FLG as the local gate electrode. Optical microscope image (bottom) of the 1L-$WSe_2$ device, showing FLG contacts, source (S), drain (D) and gate (G) electrodes. The diameters of the focused pump and probe beams are drawn to scale. (**b**) Drain current, $I_D$ measured as a function of applied gate-source voltage, $V_{GS}$ for the 1L-$WSe_2$ device. The inset shows the same data with the vertical axis on a logarithmic scale. The gray line is the gate leakage current, $I_G$. (**c**) Schematic (top) of the $WS_2$ device architecture with $SiO_2$/Si acting as the global back-gate. Optical microscope image (bottom) of the $WS_2$ device. (**d**) $I_D$ as a function of $V_{GS}$ for the 1L-$WS_2$ device. The curves correspond to various drain-source voltages, $V_{DS}$, as indicated.

## 2.2 Optical characterization at room temperature

Optical characterization of the 1L-$WS_2$ device at room temperature and $V_G = 0$ V was performed by Raman and PL spectroscopy using a Horiba LabRam HR Evolution equipped with a 100x objective (NA: 0.9) and 514 and 532 nm excitation sources. The incident power was maintained below 1 mW to avoid sample damage or heating effects.

An optical image, shown in Figure S2**a**, indicates various positions where PL and Raman spectra were acquired. Figure S2**b** shows the PL spectrum of both *h*BN-encapsulated 1L-$WS_2$, and 1L-$WS_2$ in contact with an FLG electrode, showing PL quenching of 92%. The spectrum displays two main peaks which are well described using Lorentzian lineshapes, with a centre energy at 1.999 eV and 1.956 eV, which we assign to emission from the neutral exciton ($X^0$) and negatively-charged trion ($X^-$) species, respectively. The energy difference between the resonances of $\sim 43$ meV is in reasonably good agreement with the expected binding energy of $X^-$ in 1L-$WS_2$.[12–14]

Figure S2**c** shows the Raman spectrum of *h*BN-encapsulated 1L-$WS_2$. The frequency and full width half maximum (FWHM) for the labeled modes are extracted using Lorentzian fitting and found to be 354.4 $\pm 0.2$ $cm^{-1}$ (9.9 $\pm 0.2$ $cm^{-1}$), 359.1 $\pm 0.2$ $cm^{-1}$ (2.4 $\pm 0.2$ $cm^{-1}$) and 421.3 $\pm 0.2$ $cm^{-1}$ (2.1 $\pm 0.2$ $cm^{-1}$) for the 2LA(M), $E'$ and $\mathrm{A}'_1$ modes, respectively. The intensity ratios defined by the peak heights I($A'_1$)/I($\mathrm{E}'$) and I(2LA(M))/I($E'$) were found to be $\sim 0.7$ and $\sim 1.4$, respectively. We also observe additional peaks labeled 1-8 with peak positions and assignments[15] indicated in Table S1. The intense PL, position of the $\mathrm{A'}_1$ mode, and intensity ratios are evidence for the 1L nature of the $WS_2$.[15,16]

For the hBN spectrum in Figure S2**d**, the $E^1_{2\mathrm{g}}$ frequency of 1366.8 $\pm 0.2$ $cm^{-1}$ and its FWHM of 7.7 $\pm 0.2$ $cm^{-1}$ are consistent with bulk-like *h*BN.[18] For the graphene flakes in Figure S2**d**, the frequency of the G peak was $\sim 1583.0 \pm 0.2$ $cm^{-1}$ and its FWHM was 12.0 $\pm 0.2$ $cm^{-1}$), while the 2D peak is indicative of FLG[17]

Table S1: Peak frequencies and assignements extracted from Lorentzian fitting for each of the peaks labelled 1-8 according to Ref.[15]

| Label | Peak Assignment | Peak Position ($cm^{-1}$) |
| --- | --- | --- |
| 1 | LA(M) | 178.2 $\pm 0.2$ |
| 2 | LA(K) | $\sim 195$ |
| 3 | $\mathrm{A}_{1g}$(K) - LA(K) | $\sim 213$ |
| 4 | $\mathrm{A}_{1g}$(M) - LA(M) | 232.6 $\pm 0.2$ |
| 5 | $\mathrm{A}_{1g}$(M) - ZA(M) | $\sim 266$ |
| 6 | $\mathrm{E}^2{}_{2g}(\Gamma)$ | 299.7 $\pm 0.2$ |
| 7 | LA(M) + TA(M) | $\sim 314$ |
| 8 | E”(M) | $\sim 328$ |

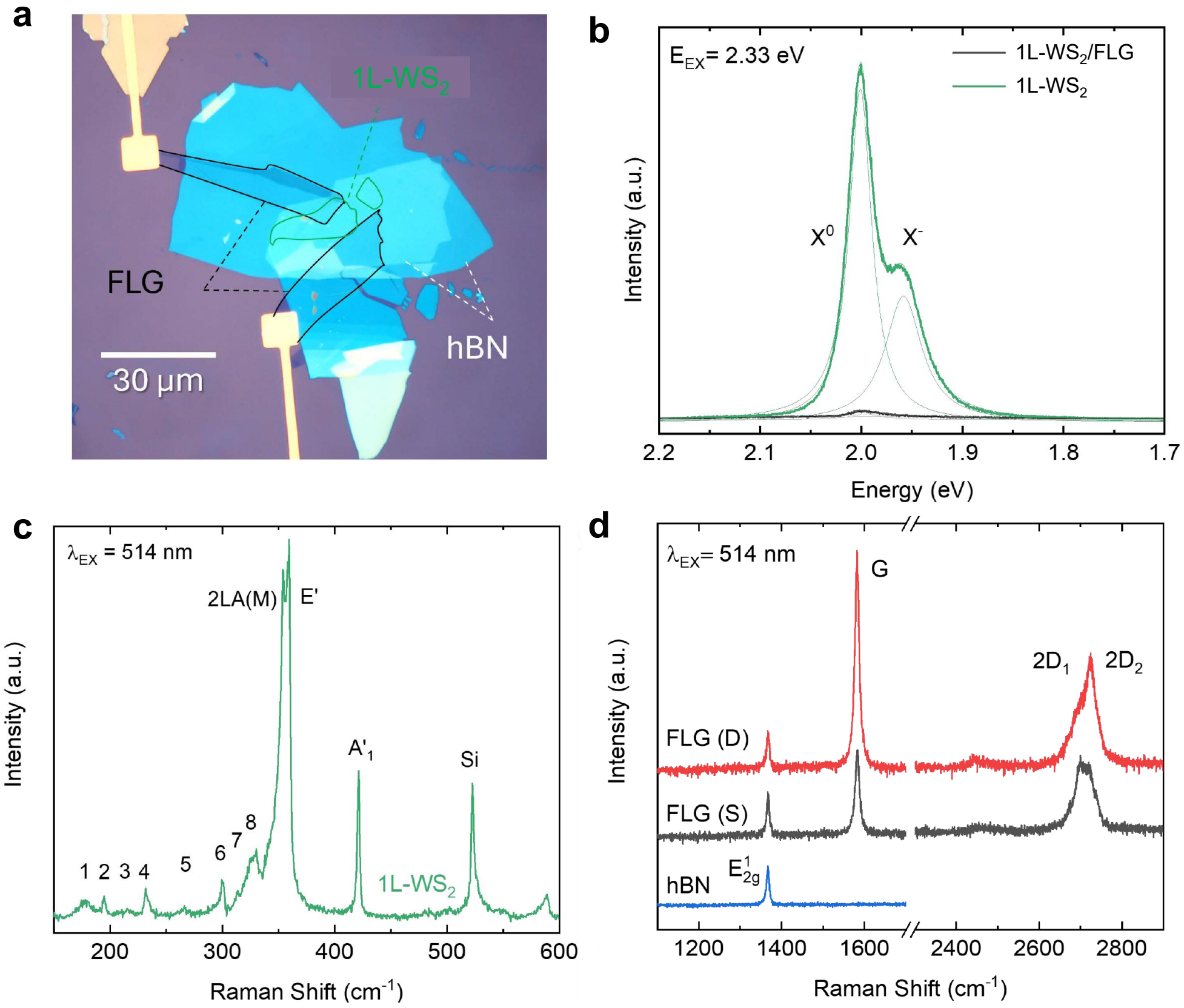


Figure S2: **Optical characterization of the 1L-$WS_2$ device at room temperature and zero applied gate voltage**. (**a**) Optical microscope image of the 1L-$WS_2$ device with outlines of the 1L-$WS_2$ and FLG flakes annotated. (**b**) PL spectrum for hBN encapsulated 1L-$WS_2$ (green) showing the neutral exciton, $X^0$ and trion, $X^-$ emission and a spectrum for 1L-$WS_2$/FLG (grey) showing PL quenching due to the contact between 1L-$WS_2$ and FLG. (**c**) Raman spectra of 1L-$WS_2$. (**d**) Raman spectra of the FLG corresponding to the uppermost (black) and lowermost flakes (red) in the optical microscope image, and $h$BN (blue). Raman spectra were acquired using 514 nm excitation ($\sim$2.41 eV) and PL was acquired using with 532 nm excitation ($\sim$2.3 eV)

## 3 Exciton and trion dynamics in 1L-$WS_2$

In addition to the dynamics of the 1L-$WS_2$ device shown in Figure 3 of the main text, for completeness we show all of the measured ultrafast spectroscopy data in the form of differential reflectivity maps, $\Delta R/R$ and corresponding transient spectra in Figure S3 for each applied $V_G$ .

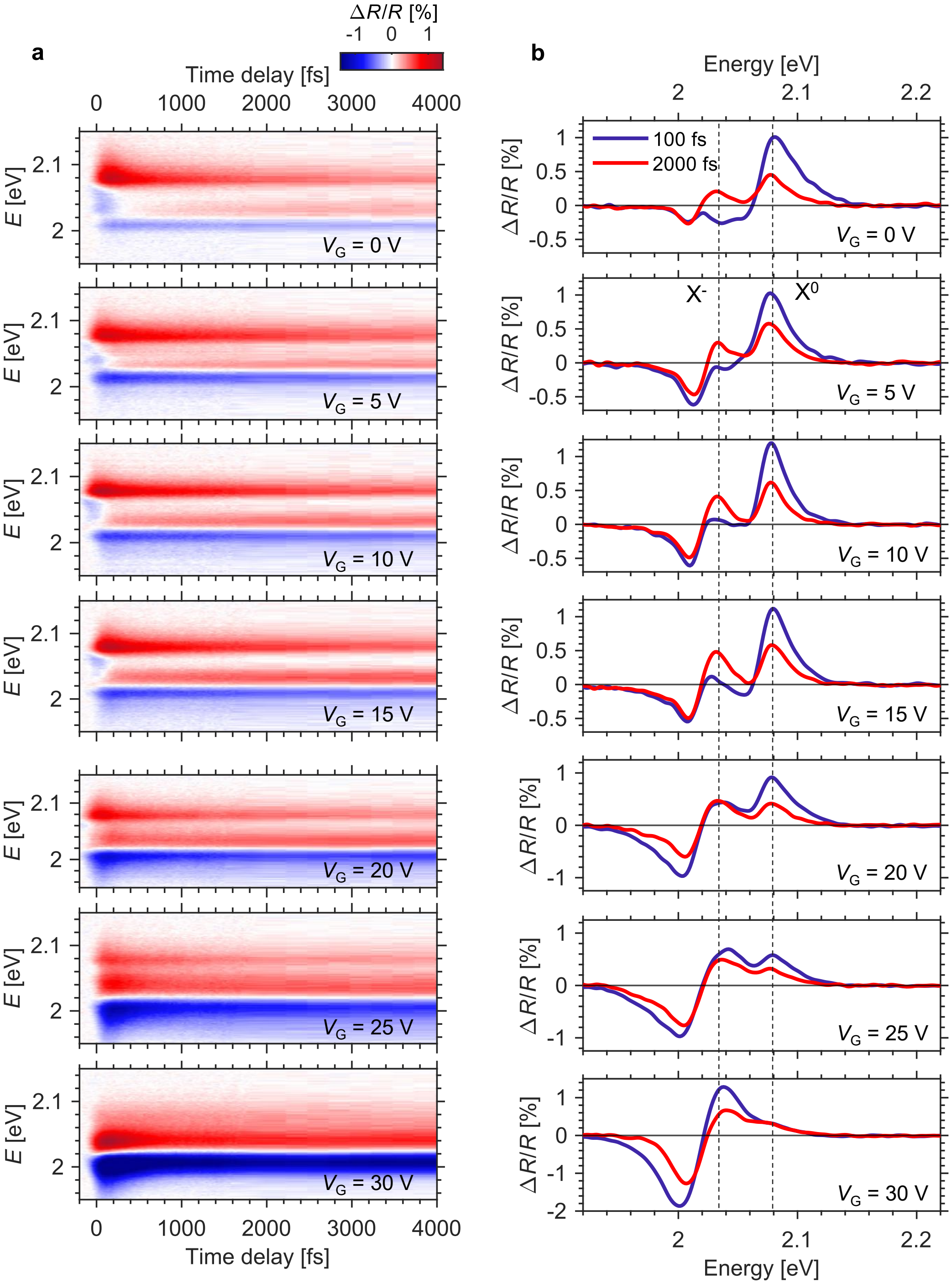


Figure S3: **Out-of-equilibrium exciton and trion dynamics in 1L-$WS_2$ a.** Differential reflectivity map, $\Delta R/R$ for various applied $V_G$ , as indicated. **b.** Transient spectra extracted at $t = 100$ and 2000 fs delay. The energies of the neutral exciton ($X^0$) and trion ($X^-$) resonances are highlighted.



\end{document}